\documentclass[pdflatex,sn-mathphys-ay]{sn-jnl}

\usepackage{graphicx}
\usepackage{multirow}
\usepackage{amsmath,amssymb,amsfonts}
\usepackage{amsthm}
\usepackage{mathrsfs}
\usepackage[title]{appendix}
\usepackage{xcolor}
\usepackage{textcomp}
\usepackage{manyfoot}
\usepackage{booktabs}
\usepackage{algorithm}
\usepackage{algorithmicx}
\usepackage{algpseudocode}
\usepackage{listings}

\usepackage{tabularx}
\usepackage{array}

\theoremstyle{thmstyleone}

\theoremstyle{thmstyletwo}

\theoremstyle{thmstylethree}

\begin{document}

\title{User Signals Transfer Across Platforms: A Cross-Platform Study of Reposting Prediction on Bluesky and X}

\author*[1]{\fnm{Ziming} \sur{Xu}}\email{ziming.xu.22@ucl.ac.uk}
\author[1]{\fnm{Shi} \sur{Zhou}}\email{s.zhou@ucl.ac.uk}
\author[1,2]{\fnm{Ingemar} \sur{J. Cox}}\email{i.cox@ucl.ac.uk}
\affil[1]{\orgdiv{Centre for Artificial Intelligence, Department of
Computer Science}, \orgname{University College London}, \orgaddress{\city{London}, \country{United Kingdom}}}
\affil[2]{\orgdiv{Department of Computer Science}, \orgname{University of Copenhagen}, \orgaddress{\city{Copenhagen}, \country{Denmark}}}

\abstract{

Reposting is a core mechanism of information diffusion on online social networks, and predicting whether a recipient will repost a given post has been studied extensively, almost always within a single platform. It remains unclear whether reposting predictors generalise across platforms with different user populations, content cultures, and interaction dynamics.
This study asks whether an individual-level reposting model learned on one platform can predict reposting behaviour on another. We compare Bluesky and X (formerly Twitter) on three shared hashtags (\#Brexit, \#Climatechange, \#Covid), formulating the task as binary recipient-level prediction from 67 message-content features (M) and 182 user-behaviour features (U) using XGBoost. We conduct three experiments -- intra-platform, cross-platform (both directions, without target-platform training data), and joint-platform (fixed-size training sets mixing both platforms) -- and evaluate under mixed-hashtag, per-hashtag, and out-of-distribution (OOD) hashtag settings. 
Cross-platform prediction proves feasible: models trained on one platform retain substantial performance on the other, and user-behaviour features are far more transferable than message-content features. User-feature models retain mean F1 scores around 0.54–0.63 even under combined platform and topic shifts, whereas message-feature models collapse (F1$\approx$0.02–0.19). Joint-platform training further shows that adding only 10\% target-platform data substantially closes the gap to intra-platform performance, with diminishing returns thereafter. The results identify portable, platform-invariant patterns in user relationships and behaviour behind reposting decisions, and suggest a practical route to deploying reposting predictors on new platforms with limited labelled data.
}


\maketitle

\section{Introduction}

Online social networks have become important environments for communication, information exchange and public discussion. 
A central mechanism of information diffusion within online social networks is \emph{reposting}, through which users share content created by others. 
Understanding and predicting reposting behaviour is therefore important for studying how information spreads through social networks. 
In particular, individual-level reposting prediction seeks to determine whether a specific user (recipient) will repost a given post from another user (sender). 
This task provides a direct way to investigate the factors influencing individual sharing decisions and their contribution to information diffusion.

Reposting prediction has been extensively studied using a variety of machine learning approaches and predictive features~\citep{xu2012analyzing,zhang2013social,hoang2016microblogging,jiang2019retweeting,xu2025significance}.
Existing research has demonstrated the predictive value of both message content and user characteristics, including social relationships, historical activity and interests. 
However, prediction models have typically been developed and evaluated within individual social platforms. 
As a result, an important question remains: \emph{can predictive models trained on one social platform generalise to another?}

This question is particularly relevant because social platforms differ in their user populations, content distributions, social networks, and mechanisms of information discovery. 
Previous research has identified differences in interaction structures and information diffusion patterns across social media platforms~\citep{cinelli2021echo}. 
These differences may affect the factors associated with individual reposting decisions and, consequently, the generalisability of prediction models.
Nevertheless, reposting represents a common form of human sharing behaviour across social networks, raising the possibility that certain predictive patterns may extend beyond individual platforms.
Investigating whether such common patterns exist can advance our understanding of human sharing behaviour across different social environments and establish whether prediction models can be applied beyond the platforms on which they were trained.

In this work, we systematically investigate the cross-platform generalisation of individual-level reposting prediction between Bluesky and X (formerly Twitter). 
We focus on two related questions. 
First, can a model trained on one platform directly predict reposting behaviour on another, without requiring training data from the test platform?
Second, which predictive features generalise more effectively across platforms?
We distinguish between \emph{message features}, which describe the content of a candidate post, and \emph{user features}, which characterise the sender, recipient, their social relationships and historical behaviour. 
By examining these feature groups separately and in combination, we investigate the extent to which different predictive signals generalise across social platforms.

To investigate these questions, we conduct a systematic evaluation of cross-platform reposting prediction between Bluesky and X.
We first evaluate intra-platform prediction on both platforms to establish their predictive patterns.
We then examine direct cross-platform prediction by training models on one platform and evaluating them on the other, in both directions.
Finally, we investigate joint-platform prediction by incorporating varying proportions of data from both platforms into training while keeping the training-set size fixed, and then evaluate the model on the other platform.
Across these experiments, we evaluate model performance under three settings: mixed-hashtag, per-hashtag, and out-of-distribution (OOD) hashtag prediction.

Our experiments reveal several important findings.
First, user and message features exhibit broadly consistent predictive patterns within Bluesky and X.
More importantly, direct cross-platform reposting prediction is feasible: models trained on one platform retain substantial predictive performance when applied to the other, even without training data from the test platform.
Crucially, user features exhibit strong transferability across platforms, whereas message features experience substantial performance degradation.
Finally, joint-platform prediction shows that incorporating a small amount of data from the test platform can improve prediction performance, but the benefits diminish as more data are added.

Together, these findings demonstrate that reposting prediction models can generalise across social platforms without retraining, reducing the need for platform-specific training data.
More broadly, our study reveals common predictive patterns underlying human sharing behaviour across different social environments.
These findings provide new insights into the generality of reposting behaviour and contribute to a broader understanding of human behaviour and information diffusion in online social networks.

\section{Background}

\subsection{Bluesky and X}

Bluesky and X (formerly Twitter) are online social networks that enable users to publish posts, follow other accounts and interact with content through reposting, replying, quoting and liking.
X is an established social media platform where users share information and participate in public discussions.
Bluesky is a newer, decentralised social network built on the AT Protocol~\citep{kleppmann2024bluesky}, providing similar core social interactions while adopting a different platform architecture.

On both platforms, users can discover content through feeds based on accounts they follow, as well as algorithmically curated recommendations.
These mechanisms allow users to encounter content beyond their immediate social connections.

Reposting is a common interaction mechanism on both platforms.
A repost shares an existing post with the reposter's followers without adding commentary. 
The shared reposting functionality provides a common behavioural task for investigating individual-level reposting prediction across Bluesky and X, despite differences in their platform architectures, user populations and content discovery mechanisms.

\subsection{Individual-Level Reposting Prediction}

Individual-level reposting prediction models whether a specified recipient will repost a post from a sender~\citep{xu2025significance}. This sender--post--recipient formulation captures an individual contribution to information diffusion. It differs from predicting aggregate post popularity~\citep{Ma2013OnTwitter}, cascade growth~\citep{li2017deepcas,xu2021casflow}, or the next reposter in an observed cascade~\citep{wang2017topological,yuan2021dyhgcn}. Related recommendation tasks rank posts for a user~\citep{feng2013retweet} or potential reposters for a post~\citep{luo2013will}. 

A wide range of models, from traditional machine learning methods to deep neural networks, have been applied to individual-level reposting prediction.
For example,
\cite{xu2012analyzing} compared social-, content-, tweet- and author-related features using support vector machine and decision trees. 
\cite{zhang2013social} employed logistic regression to predict reposting behaviour using features derived from social influence and network structure.
Factorisation models have also been used to capture latent preferences and reposting tendencies ~\citep{hoang2016microblogging,jiang2019retweeting}.
Recent research has further explored large language models for reposting prediction~\citep{xu2025significance}, alongside language-model-based approaches to social media user representation and classification~\citep{jiang2025social,guo2025somermultiviewuserrepresentation}.
Prior studies have reported strong performance from decision trees relative to other models in individual-level reposting prediction~\citep{xu2012analyzing,zhu2023path,xu2025significance}.

Across these approaches, the principal inputs are message content describing the candidate post and user characteristics describing the sender, recipient and their relationships. 
Message features capture various aspects of message content, including topics, sentiment, emotions and linguistic characteristics.
User features capture complementary aspects of users' profiles, interests, social connections and activity.
Given the extensive and diverse nature of the features, we elaborate on the taxonomy of these features in Section~\ref{sec:features}.

Previous studies have demonstrated that these features are relevant and can predict individual reposting behaviour~\citep{jerez2026human,luo2013will,lampos2014predicting,he2021cannot,xu2012analyzing}. 
However, their predictive effectiveness has primarily been established within individual social platforms, leaving their generalisability across platforms less understood.

\subsection{Evaluation of Reposting Prediction}

Existing studies on individual-level reposting prediction have primarily evaluated models using random splits of the collected data~\citep{xu2012analyzing,zhang2016retweet,firdaus2021retweet}.
Under this evaluation setting, training and test sets typically contain posts from the same topics, allowing models to learn and exploit predictive patterns associated with familiar content and user populations.
While such evaluations are useful for assessing predictive performance under similar data conditions, they do not necessarily reflect how well models generalise when the test data differ from the training data.

To provide a more comprehensive assessment, out-of-distribution (OOD) evaluation complements conventional in-distribution (random split) evaluation by examining model performance under distribution shifts, where training and test data follow different distributions~\citep{arjovsky2020out,liu2021towards}.
For example, \cite{xu2025significance} investigated reposting prediction under topic distribution shifts on X, using a leave-one-topic-out evaluation, where models were trained on a set of topics and tested on a previously unseen topic.
Their results showed that message features experienced substantial performance degradation on unseen topics, whereas user features demonstrated stronger generalisation across topics.

These findings highlight the importance of evaluating predictive models under both familiar and shifted data conditions, as different evaluation settings can reveal substantially different predictive performance and feature effectiveness.
Beyond topic shifts, differences between social platforms introduce another important dimension of model generalisation.

\subsection{Cross-Platform Reposting Prediction}

Cross-platform prediction examines whether predictive models or knowledge learned from one social platform can be applied to another.
This problem is challenging because social platforms differ in their user populations, content, social structures and interaction mechanisms.
Existing cross-platform studies have explored various approaches, including integrating data from multiple platforms, learning shared or aligned representations, and transferring knowledge between platforms.
These approaches have been applied to tasks such as recommendation, user behaviour prediction and information diffusion analysis.

For example, 
\cite{zhong2012comsoc} combined social relationships and behavioural records from multiple social networks with shared users to predict user-item interactions such as movie watching and music collection. 
\cite{man2017cross} used movies shared between MovieLens and Netflix to learn a mapping between their item representations, allowing movies with limited ratings on Netflix to be represented using information from MovieLens and recommended to Netflix users.

However, both approaches rely on known correspondences between users or items across platforms, limiting their applicability when such correspondences are unavailable.

More recently, \cite{gerard2026bridging} adopted a different approach by connecting users across X and Truth Social through their participation in similar narratives, without requiring shared user identities or direct interactions. The resulting unified network supported information operation detection, ideological stance prediction, and prediction of users' future engagement with specific topics.

Another line of research has examined whether common prediction methods can be applied across different social platforms. \cite{liu2022crosscas} proposed a unified Hidden Markov Model framework for predicting information cascade activities, including repository forks and watches on GitHub, cascades of reposts on X, and cascades of comments on Reddit. 

However, the framework was trained and evaluated separately on each platform, demonstrating the applicability of a common prediction method across different environments rather than the generalisation of a trained model from one platform to another.

Despite growing interest in cross-platform modelling, the direct cross-platform generalisation of individual-level reposting prediction models remains largely unexplored.

\section{Methodology}

\subsection{Task Formulation}

We define reposting prediction at the individual level as predicting whether a user (recipient) will repost a given post created by another user (sender). 
In this study, we consider the following three elements involved in a reposting action:
\begin{itemize}
    \item \textbf{$M$, the message}, or text content, of a post. 
    \item \textbf{$U_S$, the sender}, the user who created the  post. 
    \item \textbf{$U_R$, the recipient}, the user who may repost the post. 
\end{itemize}

Specifically, we learn a binary classification model $f$ to predict the label $y$,  
\begin{equation}
\label{eq:problem}
f(M, U_S, U_R) \rightarrow y \in \{0, 1\} \, ,
\end{equation}
where $y=1$ means the recipient will repost the post from the sender, and $y=0$ otherwise. 

\subsection{Data}

We construct reposting prediction datasets from two online social networks, Bluesky and X (formerly Twitter). To enable direct comparisons between platforms while controlling for topic differences, we focus on three hashtags shared by both platforms: \#Brexit, \#Climatechange, and \#Covid.

\subsubsection{Bluesky Data}

We use the publicly available Bluesky dataset released by~\cite{failla2024m}.  
We extract posts containing the three shared hashtags.

We apply the following selection criteria to focus on English posts and active users.
(1) English-only Posts. We retain only posts annotated exclusively as English, excluding posts in any other languages and multilingual posts.
(2) Active Users. Following previous studies~\citep{ergu2019predicting,arnoux201725}, we retain only users with at least 25 posts in total to ensure sufficient information about their online activity. 
We also exclude users who post more than 50 times per day, since such an exceptionally high activity level is often associated with automated accounts~\citep{howard2016bots}.

After these selections, the resulting dataset contains 13,821 posts, including 7,581 observed reposting events, involving 5,824 users, between 1 July 2023 and 18 March 2024 (inclusive).
For each user, we also extract their historical posts for characterising their past activity and relationships with other users. This collection contains 4,252,653 posts from the same observation period, excluding posts containing any of the three selected hashtags.

\subsubsection{X Data}

We use X data collected through the Twitter API under academic access in the previous study~\citep{xu2025significance}. 
We select posts containing \#Brexit, \#Climatechange, or \#Covid. The resulting dataset contains 12,448 posts, including 8,126 observed reposting events, involving 9,178 users, between 5 and 14 August 2022 (inclusive).
The dataset also includes 454,643 historical posts, with up to 50 posts collected per user.

\begin{table}[!t]
\centering
\caption{Statistics for the three shared hashtags}
\label{tab:shared_hashtag_corpus_counts}
\begin{tabular}{lrrrrrr}
\toprule
& \multicolumn{3}{c}{Bluesky} & \multicolumn{3}{c}{X} \\
\cmidrule(lr){2-4}\cmidrule(lr){5-7}
Hashtag & Posts & Reposts & Users
        & Posts & Reposts & Users \\
\midrule
\#Brexit        & 3,388 & 2,497 & 1,094 & 5,168 & 3,776 & 3,691 \\
\#Climatechange & 3,680 & 1,452 & 1,849 & 3,255 & 2,167 & 2,449 \\
\#Covid         & 6,753 & 3,632 & 2,881 & 4,025 & 2,183 & 3,038 \\
\midrule
\textbf{Total}  & 13,821 & 7,581 & 5,824 & 12,448 & 8,126 & 9,178 \\
\bottomrule
\end{tabular}
\end{table}

\subsection{Construction of Prediction Datasets}

A positive instance is defined as an observed reposting event $(M_h, U_S, U_R)$, where a post $M_h$ with a hashtag $h$ was created by a sender $U_S$ and was reposted by a recipient $U_R$.
Correspondingly, a negative instance is $(M^{*}_h, U_S^{*}, U_R)$, where the same recipient $U_R$ did not repost another post $M^{*}_h$ with the same hashtag $h$ created by a sender $U_S^{*}$ (it is possible that $U_S$=$U_S^{*}$)~\citep{xu2025significance}.

To ensure temporal comparability, we select negative posts created within a 24-hour window. 
For X, this window covers the 24 hours preceding the observed reposting time. 
For Bluesky, where reposting timestamps are unavailable, we approximate the reposting time as 12 hours after the positive post's creation, resulting in a symmetric $\pm$12-hour window around the post's creation~\citep{wang2021empirical}.

For each positive instance, we select the five most similar negative instances from the candidates satisfying the above constraints.
Similarity is measured using the cosine distance between feature vectors containing all message- and sender-related features.

By selecting such negative instances for each positive instance rather than sampling at random, we construct a far more rigorous test: these closely matched cases eliminate easy discriminatory signals, making prediction substantially more challenging and ensuring measured performance reflects genuine, robust predictive power.

To equalise sample sizes across platforms, we subsample each hashtag on each platform to 1,300 positive and 6,500 negative instances.
Each platform therefore contributes 3,900 positives and 19,500 negatives.
These fixed-size samples are used throughout the cross-platform and joint-platform experiments.

\subsection{Features}
\label{sec:features}
We follow the feature set from the previous reposting study on X~\citep{xu2025significance}, retaining features available on both platforms, including 67 message (M) and 182 user (U) features, which comprise 22 user profile (U-P) features, 26 user historical action (U-HA) features, and 134 user historical message (U-HM) features.

\subsubsection{Message Features (M)} 

From the message text of a post, we extract 67 message features, covering topic~\citep{antypas2022twitter,hong2011predicting,martin2016exploring,zhu2023path,firdaus2021retweet,hoang2016microblogging}, language style~\citep{barbieri2020tweeteval,feng2013retweet,khabiri2009analyzing,chen2020event}, 
readability~\citep{khabiri2009analyzing}, 
sentiment~\citep{hutto2014vader,robertson2023negativity,zhao2018comparative,firdaus2021retweet,upadhyaya2022spotting}, 
emotion~\citep{paletz2023emotional,robertson2023negativity,wang2021effect,firdaus2021retweet,upadhyaya2022spotting}, 
hate speech~\citep{mousavi2022effective}. 
These features capture different aspects of post content and are calculated using publicly available language models and tools (see Appendix~\ref{app:features}). 

\subsubsection{User Features (U)}

User features characterise both the sender and recipient, including their profiles, historical activity, and interactions. We divide them into three categories:

\begin{itemize}

\item User Profile Features (U-P).
These features describe user characteristics and social relationships, including follower and following counts~\citep{paletz2023emotional,martin2016exploring,zhou2020realistic,chen2020event,upadhyaya2022spotting}, posting activity (e.g., the number of posts created since registration)~\citep{luo2013will,huberman2008social,martin2016exploring,upadhyaya2022spotting}, network centrality (e.g., indegree and LeaderRank)~\citep{zhu2023path}, and whether the sender and recipient follow each other~\citep{xu2012analyzing,upadhyaya2022spotting}. 

\item User Historical Action Features (U-HA).
These features characterise users' past activity and interactions, including the proportion of reposts among their historical posts~\citep{feng2013retweet,zhu2023path}, average posting intervals~\citep{feng2013retweet,upadhyaya2022spotting}, and the frequency of historical interactions between the sender and recipient~\citep{luo2013will,xu2012analyzing}.

\item User Historical Message Features (U-HM).
These features summarise the content of users' historical posts by aggregating message features for both the sender and recipient. 
These features describe historical interests and communication patterns, such as topic interests and language style, inferred from users' historical posts.

\end{itemize} 

The complete feature list and definitions are provided in Appendix~\ref{app:features} (Tables~\ref{app:Mfeatures}, \ref{app:Ufeatures}, and~\ref{app:HUfeatures}).

\subsection{Model}

Decision Trees (DT) remain a competitive choice for reposting prediction~\citep{zhu2023path,xu2012analyzing,xu2025significance}. 
In this study, we use XGBoost, a gradient-boosted decision tree algorithm, to examine how prediction performance changes when different feature groups are used for training. 
Specifically, DT-M uses message (M) features, DT-U uses user (U) features, including U-P, U-HA, and U-HM, and DT-ALL uses the concatenation of M and U.

We implement the DT model with XGBoost and tune hyperparameters for each data split of each dataset. The most frequently used hyperparameters include a maximum depth of 11, a learning rate of 0.3, a number of estimators of 100, a minimum child weight of 1, a subsample ratio of 1.0, and a positive class weight of 2.0. For more details, please refer to Appendix~\ref{app:DT_parameters}.

\subsection{Experimental Design}

\begin{figure*}[!t]
\centering
\includegraphics[width=\linewidth ]{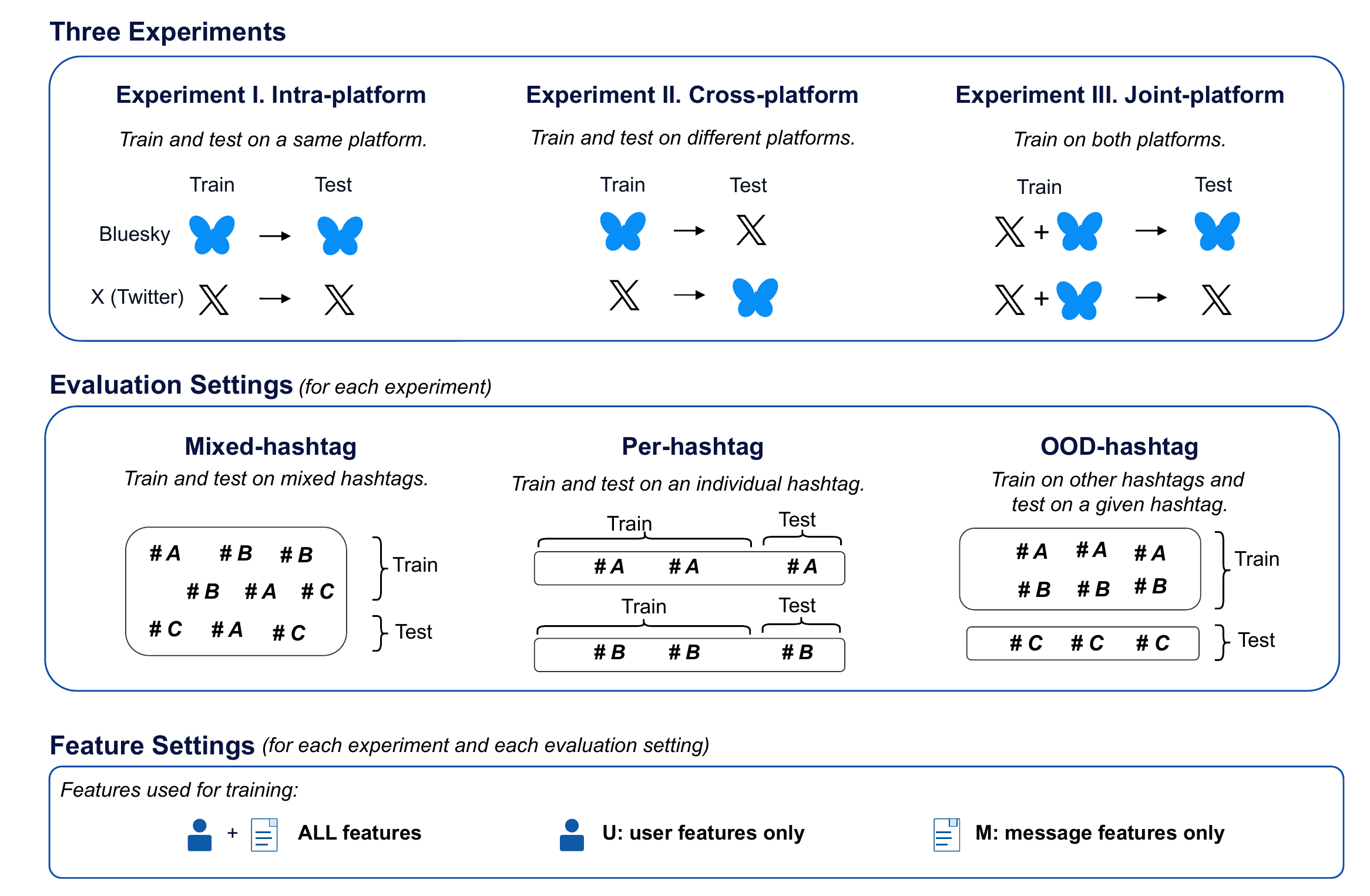}
\caption{Overview of the three experiments, and evaluation and feature settings.
Three experiments define the training and test platform configurations: intra-platform, cross-platform, and joint-platform prediction.
Three evaluation settings specify how hashtags are divided for training and testing: mixed-hashtag, per-hashtag, and OOD-hashtag. 
Three feature settings specify the model inputs: combination of user and message features (ALL), user features only (U), and message features only (M).}
\label{fig:exp_overview}
\end{figure*}

We conduct \textbf{three experiments} to investigate individual-level reposting prediction within and across Bluesky and X, as illustrated in Figure~\ref{fig:exp_overview}. 
\begin{itemize}
    \item \textbf{Experiment I} evaluates intra-platform prediction by training and testing models separately on each platform. 
    \item \textbf{Experiment II} investigates cross-platform prediction by training models on one platform and testing them on the other, without using training data from the test platform. 
    \item \textbf{Experiment III} examines joint-platform prediction by combining training data from both platforms in varying proportions (from 0\% to 100\% in 10\% increments) while keeping the total training-set size fixed.
\end{itemize}

\textbf{Each experiment considers three evaluation settings}: mixed-hashtag, per-hashtag, and OOD-hashtag, using three shared hashtags: \#Brexit, \#Climatechange, and \#Covid.
\begin{itemize}
    \item \textbf{Mixed-hashtag} evaluation: data from all three hashtags are pooled.
    This setting employs Monte Carlo cross-validation with ten random splits, each dividing the data into training (63\%), validation (7\%), and test (30\%) sets.
    \item \textbf{Per-hashtag} evaluation: models are trained and tested separately on each hashtag. 
    This setting uses the same Monte Carlo cross-validation as mixed-hashtag evaluation.
    \item \textbf{OOD-hashtag} evaluation: models are trained on two hashtags and tested on the remaining hashtag, assessing generalisation to previously unseen hashtags.
    The training data are divided into ten folds, with nine used for training and one for validation in each run. Each fold serves as the validation set once, while the test set remains fixed.
\end{itemize}

\textbf{Across all experiments and evaluation settings, we compare three feature settings}: message features only (\textbf{M}), user features only (\textbf{U}), and all features (\textbf{ALL}). 

To prevent information leakage, sender–recipient pairs in the test set are excluded from the training set.
Prediction performance is measured using the F1 score, reported as mean $\pm$ standard deviation over ten runs. 
We first compute the mean $\mu_i$ and standard deviation $\sigma_i$ of the F1 scores across the 10 cross-validation folds for each hashtag $i$.
To summarise performance across 3 hashtag-specific experiments, we compute the overall mean across the 3 hashtags and the corresponding overall standard deviation, as
 \begin{equation}
 \label{eq:std}
 \bar\sigma = \sqrt{\frac{1}{3}\sum_{i=1}^{3} \sigma_i^2 + \frac{1}{3}\sum_{i=1}^{3} (\mu_i - \bar{\mu})^2} \, ,
 \end{equation}
by treating the results from the 3 hashtags as equally weighted components of a mixture distribution. 

\section{Results}

\subsection{Experiment I: Intra-Platform Prediction}

\begin{table}[t]
\centering
\caption{\textbf{Intra-platform reposting prediction (Experiment I)}, where training and testing are on the same platform (i.e., B$\to$B and X$\to$X). Performance is measured by F1 score (mean $\pm$ standard deviation) under different evaluation settings (mixed-hashtag, per-hashtag, and OOD-hashtag) and feature settings (all features, user features only, and message features only) on platforms Bluesky and X, respectively. 
}
\label{tab:f1_results}
\begin{tabular}{c|c|l|ccc}
\toprule
Evaluation &
\multirow{2}{*}{\textbf{Platform}} &
\multirow{2}{*}{\textbf{Hashtags}} &
\multicolumn{3}{c}{Feature settings} \\
{settings} & & & \textbf{ALL} & \textbf{U} & \textbf{M} \\
\midrule

\multirow{2}{*}{\textbf{Mixed-hashtag}}
& Bluesky & (The 3 hashtags)
& \textbf{0.667}\tiny{$\pm$0.011}
& 0.586\tiny{$\pm$0.016}
& 0.597\tiny{$\pm$0.011} \\

\cmidrule(lr){2-6}
& X & (The 3 hashtags)
& \textbf{0.815}\tiny{$\pm$0.010}
& 0.802\tiny{$\pm$0.007}
& 0.713\tiny{$\pm$0.012} \\

\midrule

\multirow{8}{*}{\textbf{Per-hashtag}}
& \multirow{4}{*}{Bluesky}
& \#Brexit
& 0.584\tiny{$\pm$0.017}
& 0.430\tiny{$\pm$0.042}
& 0.607\tiny{$\pm$0.025} \\
& & \#Climatechange
& 0.767\tiny{$\pm$0.012}
& 0.734\tiny{$\pm$0.016}
& 0.586\tiny{$\pm$0.019} \\
& & \#Covid
& 0.655\tiny{$\pm$0.028}
& 0.575\tiny{$\pm$0.016}
& 0.594\tiny{$\pm$0.030} \\
\cmidrule(lr){3-6}
& &  \hspace{7mm}Average 
& \textbf{0.669}\tiny{$\pm$0.078}
& 0.580\tiny{$\pm$0.127}
& 0.596\tiny{$\pm$0.027} \\
\cmidrule(lr){2-6}
& \multirow{4}{*}{X}
& \#Brexit
& 0.833\tiny{$\pm$0.008}
& 0.808\tiny{$\pm$0.008}
& 0.797\tiny{$\pm$0.013} \\
& & \#Climatechange
& 0.797\tiny{$\pm$0.012}
& 0.794\tiny{$\pm$0.008}
& 0.695\tiny{$\pm$0.028} \\
& & \#Covid
& 0.800\tiny{$\pm$0.024}
& 0.789\tiny{$\pm$0.023}
& 0.642\tiny{$\pm$0.016} \\
\cmidrule(lr){3-6}
& & \hspace{7mm}Average 
& \textbf{0.810}\tiny{$\pm$0.023}
& 0.797\tiny{$\pm$0.017}
& 0.711\tiny{$\pm$0.067} \\

\midrule

\multirow{8}{*}{\textbf{OOD-hashtag}}
& \multirow{4}{*}{Bluesky}
& \#Brexit
& 0.463\tiny{$\pm$0.005}
& 0.467\tiny{$\pm$0.002}
& 0.055\tiny{$\pm$0.038} \\
& & \#Climatechange
& 0.630\tiny{$\pm$0.031}
& 0.660\tiny{$\pm$0.009}
& 0.037\tiny{$\pm$0.018} \\
& & \#Covid
& 0.454\tiny{$\pm$0.010}
& 0.487\tiny{$\pm$0.005}
& 0.028\tiny{$\pm$0.026} \\
\cmidrule(lr){3-6}
& & \hspace{7mm}Average 
& 0.515\tiny{$\pm$0.083}
& \textbf{0.538}\tiny{$\pm$0.087}
& \underline{0.040}\tiny{$\pm$0.030} \\
\cmidrule(lr){2-6}
& \multirow{4}{*}{X}
& \#Brexit
& 0.686\tiny{$\pm$0.028}
& 0.679\tiny{$\pm$0.021}
& 0.180\tiny{$\pm$0.083} \\
& & \#Climatechange
& 0.699\tiny{$\pm$0.007}
& 0.729\tiny{$\pm$0.008}
& 0.047\tiny{$\pm$0.022} \\
& & \#Covid
& 0.743\tiny{$\pm$0.007}
& 0.742\tiny{$\pm$0.014}
& 0.169\tiny{$\pm$0.053} \\
\cmidrule(lr){3-6}
& & \hspace{7mm}Average 
& 0.710\tiny{$\pm$0.030}
& \textbf{0.716}\tiny{$\pm$0.031}
& \underline{0.132}\tiny{$\pm$0.084} \\
\bottomrule
\end{tabular}
\end{table}

Table~\ref{tab:f1_results} presents the results for intra-platform reposting prediction.

Under mixed-hashtag evaluation, the model using ALL features achieves the highest F1 scores on both Bluesky and X (0.667 and 0.815, respectively). Both U and M also demonstrate substantial predictive power. 
Similar patterns are observed under per-hashtag evaluation, where combining user and message features generally achieves the best prediction performance. 
These results highlight the complementary predictive value of user and message features when training and test hashtags overlap.

Under OOD-hashtag evaluation, user features retain strong predictive performance on previously unseen hashtags, achieving average F1 scores of 0.538 and 0.716 on Bluesky and X, respectively, slightly outperforming ALL features (0.515 and 0.710). In contrast, message features experience substantial performance degradation, with average F1 scores of 0.040 and 0.132.

Overall, intra-platform prediction reveals consistent patterns across Bluesky and X: combining user and message features is effective when training and test topics overlap, while user features provide stronger generalisation to previously unseen topics.

\subsection{Experiment II: Cross-Platform Prediction}

\begin{table}[!t]
\centering
\setlength{\tabcolsep}{4pt}
\caption{\textbf{Cross-platform reposting prediction (Experiment II)} in comparison with intra-platform prediction.}
\label{tab:cross_platform_f1}
\begin{tabular}{cl|r|ccc}

\multicolumn{6}{c}{ \textbf{Testing on Bluesky} }   \\
\toprule
\textbf{Evaluation} & \textbf{Hashtag} & {Train$\to$Test} & \textbf{ALL} features & \textbf{U} features & \textbf{M} features \\

\midrule

\multirow{2}{*}{\textbf{Mixed-hashtag}} & \multirow{2}{*}{\shortstack{(The 3 hashtags)}}

& Intra: B$\to$B & \textbf{0.667}\tiny{$\pm$0.011} & 0.586\tiny{$\pm$0.016} & 0.597\tiny{$\pm$0.011}\\
& & Cross: X$\to$B & 0.536\tiny{$\pm$0.007} & \textbf{0.538}\tiny{$\pm$0.007} & \underline{0.157}\tiny{$\pm$0.055} \\

\midrule

\multirow{8}{*}{\textbf{Per-hashtag}} &
\multirow{2}{*}{\#Brexit} & Intra: B$\to$B & 0.584\tiny{$\pm$0.017} & 0.430\tiny{$\pm$0.042} & 0.607\tiny{$\pm$0.025} \\
& & Cross: X$\to$B & 0.460\tiny{$\pm$0.006} & 0.466\tiny{$\pm$0.004} & 0.112\tiny{$\pm$0.086}\\

\cmidrule(lr){3-6}

& \multirow{2}{*}{\#Climatechange} & Intra: B$\to$B & 0.767\tiny{$\pm$0.012} & 0.734\tiny{$\pm$0.016} & 0.586\tiny{$\pm$0.019} \\
& & Cross: X$\to$B & 0.706\tiny{$\pm$0.011} & 0.704\tiny{$\pm$0.007} & 0.265\tiny{$\pm$0.025} \\

\cmidrule(lr){3-6}

& \multirow{2}{*}{\#Covid} & Intra: B$\to$B & 0.655\tiny{$\pm$0.028} & 0.575\tiny{$\pm$0.016} & 0.594\tiny{$\pm$0.030} \\
& & Cross: X$\to$B & 0.509\tiny{$\pm$0.024} & 0.496\tiny{$\pm$0.016} & 0.178\tiny{$\pm$0.050} \\

\cmidrule(lr){3-6}

& \multirow{2}{*}{\shortstack{\hspace{7mm}Average}}
& Intra: B$\to$B & \textbf{0.669}\tiny{$\pm$0.078} & 0.580\tiny{$\pm$0.127} & 0.596\tiny{$\pm$0.027} \\
& & Cross: X$\to$B & \textbf{0.558}\tiny{$\pm$0.108} & 0.555\tiny{$\pm$0.107} & \underline{0.185}\tiny{$\pm$0.086} \\

\midrule

\multirow{8}{*}{\textbf{OOD-hashtag}} & \multirow{2}{*}{\#Brexit} & Intra: B$\to$B & 0.463\tiny{$\pm$0.005} & 0.467\tiny{$\pm$0.002} & 0.055\tiny{$\pm$0.038} \\
& & Cross: X$\to$B & 0.462\tiny{$\pm$0.004} & 0.463\tiny{$\pm$0.002} & 0.210\tiny{$\pm$0.029} \\

\cmidrule(lr){3-6}

& \multirow{2}{*}{\#Climatechange} & Intra: B$\to$B & 0.630\tiny{$\pm$0.031} & 0.660\tiny{$\pm$0.009} & 0.037\tiny{$\pm$0.018} \\
& & Cross: X$\to$B & 0.705\tiny{$\pm$0.003} & 0.707\tiny{$\pm$0.005} & 0.102\tiny{$\pm$0.070} \\

\cmidrule(lr){3-6}

& \multirow{2}{*}{\#Covid} & Intra: B$\to$B & 0.454\tiny{$\pm$0.010} & 0.487\tiny{$\pm$0.005} & 0.028\tiny{$\pm$0.026} \\
& & Cross: X$\to$B & 0.496\tiny{$\pm$0.013} & 0.494\tiny{$\pm$0.003} & 0.248\tiny{$\pm$0.021} \\

\cmidrule(lr){3-6}

& \multirow{2}{*}{\shortstack{\hspace{7mm}Average}}
& Intra: B$\to$B & 0.515\tiny{$\pm$0.083} & \textbf{0.538}\tiny{$\pm$0.087} & \underline{0.040}\tiny{$\pm$0.030} \\
& & Cross: X$\to$B & \textbf{0.555}\tiny{$\pm$0.108} & \textbf{0.555}\tiny{$\pm$0.108} & \underline{0.187}\tiny{$\pm$0.077} \\

\bottomrule

~\\

\multicolumn{6}{c}{  \textbf{Testing on X} }   \\
\toprule
\textbf{Evaluation} & \textbf{Hashtag} & {Train$\to$Test} & \textbf{ALL} features & \textbf{U} features & \textbf{M} features \\
\midrule

\multirow{2}{*}{\textbf{Mixed-hashtag}} & \multirow{2}{*}{\shortstack{(The 3 hashtags)}}

& Intra: X$\to$X & \textbf{0.815}\tiny{$\pm$0.010} & 0.802\tiny{$\pm$0.007} & 0.713\tiny{$\pm$0.012} \\
& & Cross: B$\to$X & 0.565\tiny{$\pm$0.057} & \textbf{0.578}\tiny{$\pm$0.061} & \underline{0.020}\tiny{$\pm$0.015} \\

\midrule

\multirow{8}{*}{\textbf{Per-hashtag}} &
\multirow{2}{*}{\#Brexit}
& Intra: X$\to$X & 0.833\tiny{$\pm$0.008} & 0.808\tiny{$\pm$0.008} & 0.797\tiny{$\pm$0.013} \\
& & Cross: B$\to$X & 0.304\tiny{$\pm$0.090} & 0.394\tiny{$\pm$0.144} & 0.011\tiny{$\pm$0.016} \\

\cmidrule(lr){3-6}

& \multirow{2}{*}{\#Climatechange}
& Intra: X$\to$X & 0.797\tiny{$\pm$0.012} & 0.794\tiny{$\pm$0.008} & 0.695\tiny{$\pm$0.028} \\
& & Cross: B$\to$X & 0.645\tiny{$\pm$0.030} & 0.645\tiny{$\pm$0.042} & 0.033\tiny{$\pm$0.026} \\

\cmidrule(lr){3-6}

& \multirow{2}{*}{\#Covid} 
& Intra: X$\to$X & 0.800\tiny{$\pm$0.024} & 0.789\tiny{$\pm$0.023} & 0.642\tiny{$\pm$0.016} \\
& & Cross: B$\to$X & 0.659\tiny{$\pm$0.026} & 0.712\tiny{$\pm$0.025} & 0.024\tiny{$\pm$0.025} \\

\cmidrule(lr){3-6}

& \multirow{2}{*}{\shortstack{\hspace{7mm}Average}}
& Intra: X$\to$X & \textbf{0.810}\tiny{$\pm$0.023} & 0.797\tiny{$\pm$0.017} & 0.711\tiny{$\pm$0.067} \\
& & Cross: B$\to$X & 0.536\tiny{$\pm$0.174} & \textbf{0.584}\tiny{$\pm$0.163} & \underline{0.023}\tiny{$\pm$0.025} \\

\midrule

\multirow{8}{*}{\textbf{OOD-hashtag}} &
\multirow{2}{*}{\#Brexit}
& Intra: X$\to$X & 0.686\tiny{$\pm$0.028} & 0.679\tiny{$\pm$0.021} & 0.180\tiny{$\pm$0.083} \\
& & Cross: B$\to$X & 0.623\tiny{$\pm$0.034} & 0.640\tiny{$\pm$0.034} & 0.043\tiny{$\pm$0.029} \\

\cmidrule(lr){3-6}

& \multirow{2}{*}{\#Climatechange} 
& Intra: X$\to$X & 0.699\tiny{$\pm$0.007} & 0.729\tiny{$\pm$0.008} & 0.047\tiny{$\pm$0.022} \\
& & Cross: B$\to$X & 0.551\tiny{$\pm$0.045} & 0.581\tiny{$\pm$0.022} & 0.011\tiny{$\pm$0.014} \\

\cmidrule(lr){3-6}

& \multirow{2}{*}{\#Covid}
& Intra: X$\to$X & 0.743\tiny{$\pm$0.007} & 0.742\tiny{$\pm$0.014} & 0.169\tiny{$\pm$0.053} \\
& & Cross: B$\to$X & 0.581\tiny{$\pm$0.077} & 0.665\tiny{$\pm$0.042} & 0.032\tiny{$\pm$0.037} \\

\cmidrule(lr){3-6}

& \multirow{2}{*}{\shortstack{\hspace{7mm}Average}}
& Intra: X$\to$X & 0.710\tiny{$\pm$0.030} & \textbf{0.716}\tiny{$\pm$0.031} & \underline{0.132}\tiny{$\pm$0.084} \\
& & Cross: B$\to$X & 0.585\tiny{$\pm$0.062} & \textbf{0.629}\tiny{$\pm$0.049} & \underline{0.029}\tiny{$\pm$0.031} \\
\bottomrule

\end{tabular}
\end{table}

\begin{figure*}[!th]
\centering
\includegraphics[width=\linewidth]{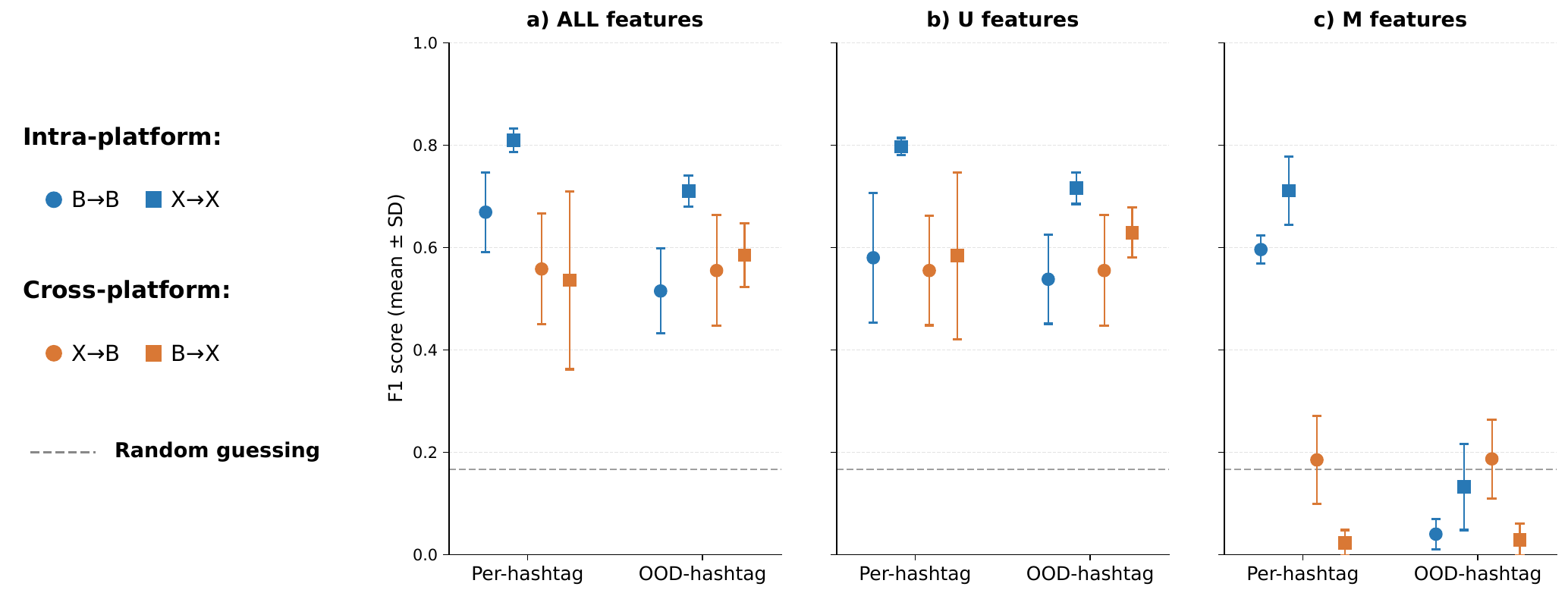}
\caption{Intra-platform and cross-platform reposting prediction performance under per-hashtag and OOD-hashtag evaluation. 
The three panels show results using (a) all features (ALL), (b) user features (U), and (c) message features (M). 
B$\rightarrow$B and X$\rightarrow$X denote intra-platform prediction, while X$\rightarrow$B and B$\rightarrow$X denote cross-platform prediction.
Points with error bars represent mean F1 scores and standard deviations averaged across three shared hashtags.
The dashed horizontal line indicates the F1 score of random-guessing (0.167), assuming random predictions follow the positive-to-negative ratio of 1:5.}
\label{fig:cross_platform_f1}
\end{figure*}

\subsubsection{Mixed-hashtag Prediction}
Cross-platform prediction achieves substantial predictive performance, particularly when using user features (Table~\ref{tab:cross_platform_f1} and Figure~\ref{fig:cross_platform_f1}). 
When using models trained on X to predict Bluesky reposting behaviour (X$\to$B), ALL and U features achieve F1 scores of 0.536 and 0.538, respectively, compared with 0.667 and 0.586 for the corresponding intra-platform baselines.
Similarly, when using models trained on Bluesky to predict X reposting behaviour (B$\to$X), ALL and U features achieve F1 scores of 0.565 and 0.578, respectively, compared with 0.815 and 0.802 for the intra-platform baselines.

In contrast, M exhibits much larger performance declines, from 0.597 to 0.157 when testing on Bluesky and from 0.713 to 0.020 when testing on X. 
Notably, U achieves comparable F1 scores to ALL in both cross-platform directions, suggesting that incorporating M features does not necessarily improve cross-platform prediction.

These results demonstrate that cross-platform reposting prediction is feasible, with user features providing substantially more transferable predictive information than message features.

\subsubsection{Per-hashtag Prediction}
The same pattern is observed when models are trained and tested separately on individual hashtags (Table~\ref{tab:cross_platform_f1}). 
Across all three hashtags and both transfer directions, U consistently outperforms M in cross-platform prediction.
For example, under \#Climatechange, U achieves F1 scores of 0.704 for X$\to$B and 0.645 for B$\to$X, substantially higher than those of M (0.265 and 0.033, respectively).
Notably, the X$\to$B performance using U approaches its intra-platform baseline of 0.734.
As illustrated in Figure~\ref{fig:cross_platform_f1}, although the extent of transferability varies across hashtags, these results highlight the stronger cross-platform transferability of user features.

\subsubsection{OOD-hashtag Prediction}
We further investigate cross-platform prediction under simultaneous platform and topic shifts, where models are trained on two hashtags from one platform and tested on the remaining hashtag from the other platform.

Despite these simultaneous shifts, models using user features retain substantial predictive performance. 
Across the three held-out hashtags, U achieves average F1 scores of 0.555 for X$\to$B and 0.629 for B$\to$X, whereas M achieves only 0.187 and 0.029, respectively.

Interestingly, the performance gap between cross-platform and intra-platform prediction becomes smaller under OOD-hashtag evaluation.
When testing on Bluesky, the absolute F1 gaps for ALL and U decrease from 0.111 and 0.025 under per-hashtag evaluation to 0.040 and 0.017 under OOD-hashtag evaluation, respectively, indicating that cross-platform prediction achieves comparable performance to intra-platform prediction. 
When testing on X, the corresponding gaps decrease from 0.274 and 0.213 to 0.125 and 0.087.

These findings demonstrate that user-related predictive patterns can transfer across both platforms and topics. 
They also suggest that the advantage of training on the same platform becomes less pronounced when predicting reposting behaviour on previously unseen topics.

\subsection{Experiment III: Joint-Platform Prediction}

\begin{figure*}[!t]
\centering
\includegraphics[width=\linewidth]{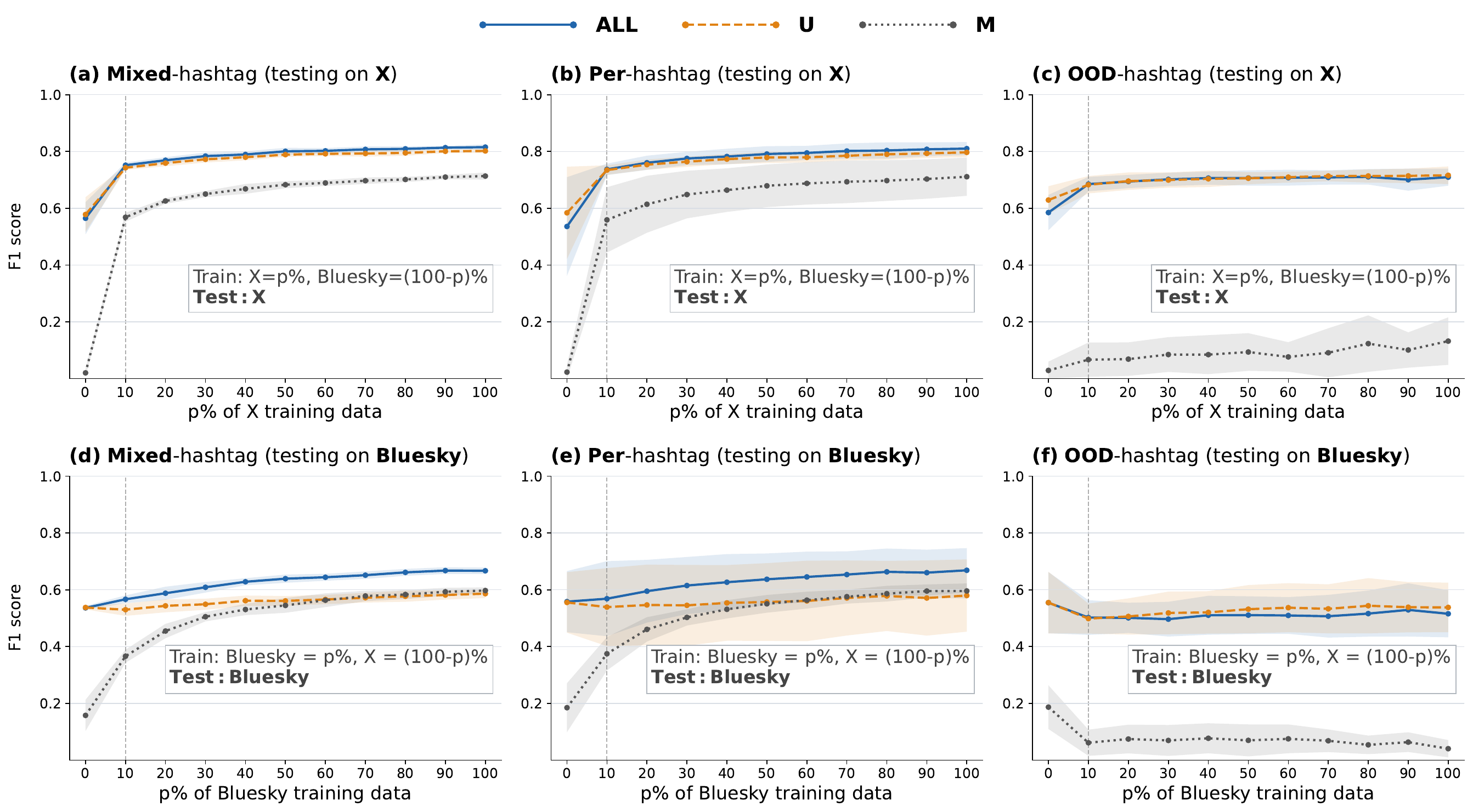}
\caption{
Joint-platform reposting prediction using a fixed-size training set composed of varying proportions of X and Bluesky data. 
Training-platform data are progressively replaced by test-platform data. 
At 0\%, all training data come from the training platform. 
At 100\%, all training data come from the test platform.
Curves show mean F1 over ten runs, with shaded standard deviations; per-hashtag and OOD-hashtag curves also average over three hashtags.}
\label{fig:adaptation}
\end{figure*}

We consider joint-platform training, where training-platform data are progressively replaced with test-platform data while keeping the total training-set size fixed. The proportion of test-platform data varies from 0\% to 100\% in 10\% increments, with 0\% corresponding to cross-platform prediction and 100\% to intra-platform prediction. We evaluate both B$\to$X and X$\to$B under all three evaluation settings and feature settings.

\subsubsection{Mixed-hashtag and Per-hashtag Prediction}

As shown in Figure~\ref{fig:adaptation}, incorporating test-platform training data generally improves prediction performance under both mixed-hashtag and per-hashtag evaluation. 
The improvement is particularly pronounced when testing on X, where introducing just 10\% of X training data leads to a substantial increase in F1 scores for ALL and U, followed by diminishing gains as the proportion increases. 
When testing on Bluesky, performance improves more gradually for ALL and U.
Meanwhile, M benefits substantially from the introduction of test-platform data in both directions, despite its limited performance in cross-platform prediction.
These results demonstrate that a small proportion of test-platform data can improve cross-platform prediction. 

\subsubsection{OOD-hashtag Prediction}

The benefits of incorporating test-platform data are considerably smaller under OOD-hashtag evaluation (Figure~\ref{fig:adaptation}). 
When testing on X, ALL and U improve with the initial introduction of 10\% X training data but show little further improvement as its proportion increases. 
When testing on Bluesky, their performance remains relatively stable across different training-data proportions, while M shows no consistent improvement. 
These findings suggest that incorporating test-platform data can help models adapt to platform-specific patterns, but does not necessarily improve their ability to generalise to previously unseen topics. 

\section{Discussion}
\label{sec:discussion}

\subsection{Transferable Predictive Patterns Across Social Platforms}

The intra-platform experiment provides an important starting point for understanding the predictive patterns across social platforms. 
We observe broadly consistent patterns in the predictive value of user and message features on Bluesky and X. 

However, predictive similarity and model transferability are fundamentally different: 
the former concerns whether the same features can predict reposting behaviour on both platforms, 
whereas the latter concerns whether a model learned on one platform can predict behaviour on the other. 
Our cross-platform experiment establishes this transferability.
Although Bluesky and X represent distinct online social environments, our findings demonstrate that individual-level reposting prediction can generalise across social platforms.

\subsection{From Predictive Importance to Cross-Platform Transferability}

The importance of user features in reposting prediction has been widely recognised in previous research~\citep{xu2012analyzing,zhang2013social,jiang2019retweeting}. 
A recent work further demonstrated that user features retain strong predictive performance on previously unseen topics~\citep{xu2025significance}.
This study advances this understanding by showing that user features are also transferable across social platforms, retaining substantial predictive power when models trained on Bluesky are applied to X, and vice versa.

Together, these findings reveal a progression in our understanding of user features: from their predictive importance within individual platforms, to their generalisability across topics, and now to their transferability across social networks. 
This provides new insights into modelling human sharing behaviour across online social networks.

\subsection{Practical Implications for Reposting Prediction}

Our findings have important practical implications for developing reposting prediction models across social platforms. 
Models trained on one platform can retain strong predictive performance on another without requiring additional training data and retraining from scratch, particularly when using user features. 
Our joint-platform experiment further shows that incorporating a small amount of test-platform data can improve prediction performance, but the benefits generally diminish as more data are added. 
This provides opportunities to transfer predictive models to new platforms where labelled data may be limited.

\subsection{Future Work}

Future research could extend our cross-platform prediction framework to a wider range of online platforms, such as Instagram, Reddit, LinkedIn, GitHub, and IMDb. Investigating information-sharing behaviour across these diverse social environments could provide further insights into the generalisability of human behaviour and the transferability of predictive models.

\section{Conclusion}

This study investigated the transferability of individual-level reposting prediction across Bluesky and X. 
Our results demonstrate that reposting prediction can be directly transferred across social platforms, with user features providing substantially more transferable predictive signals than message features. 
Furthermore, incorporating a small amount of target-platform data can improve prediction performance. 
These findings provide new insights into the common patterns of human sharing behaviour across different social environments. 
More broadly, they contribute to our understanding of human behaviour in online social systems.

\backmatter








\section*{Declarations}

\begin{itemize}
\item \textbf{Competing interests} \; The authors declare no competing interests.
\item \textbf{Data availability} \; The Bluesky data used in this study were released by~\cite{failla2024m} and are publicly available, as described in the main text. Other data are available from the corresponding author upon reasonable request.
\item \textbf{Code availability} \; The code files used for data collection, model training, and evaluation in this study are available from the corresponding author upon reasonable request.
\item \textbf{Author contribution} \; Z.X., S.Z., and I.J.C. contributed to the study design, discussions, and manuscript writing. Z.X. conducted the data analysis and prediction experiments.
\end{itemize}


\bibliography{reference}

\begin{appendices}

\section{Hyperparameters of the Decision Trees}
\label{app:DT_parameters}

We searched for the optimal hyperparameters of Decision Trees (DT) for each prediction. 
The hyperparameters were determined on the validation set. 
Searched values are provided in Table~\ref{app:table_DT_parameters}, where values marked with $^{*}$ are most frequently used.

\begin{table}[!th]
\centering
\caption{Hyperparameters of the Decision Trees}
\begin{tabular}{ll}
\toprule
Hyperparameter & Searched values \\
\midrule
\textit{max\_depth} & 7, 8, 9, 10, 11$^{*}$, 12, 13, 14, 15 \\
\textit{learning\_rate} & 0.05, 0.1, 0.15, 0.2, 0.25, 0.3$^{*}$, 0.35, 0.4 \\
\textit{n\_estimators} & 50, 100$^{*}$, 200, 400, 600, 800 \\
\textit{min\_child\_weight} & 1$^{*}$, 2, 3, 4, 5 \\
\textit{subsample} & 0.8, 0.9, 1.0$^{*}$ \\
\textit{scale\_pos\_weight} & 1, 2$^{*}$, 3, 4, 5\\
\bottomrule
\end{tabular}
\label{app:table_DT_parameters}
\end{table}

\section{Full Lists of Features}
\label{app:features}

The following tables show the full lists of Message (M) features, User Profile (U-P) features, and User Historical Action (U-HA) features. User Historical Message (U-HM) features are the aggregated Message features (M) of a sender and those of a recipient.
 
The following language models and tools are used for calculating M features.    
\begin{itemize}
    \item Topic features: Twitter-roBERTa-base\,\footnote{\,\url{https://huggingface.co/cardiffnlp}}.
    \item Language features: language-tool-python\,\footnote{\,\url{https://github.com/jxmorris12/language\_tool\_python}}, TextBlob\,\footnote{\,\url{https://github.com/sloria/textblob}}, and a Logistic Regression model trained on a public data source\,\footnote{\,\url{https://www.kaggle.com/datasets/crowdflower/twitter-user-gender-classification}}.
    \item Readability features: a Python implementation of several readability measures\,\footnote{\,\url{https://github.com/andreasvc/readability/}}.
    \item Sentiment features: VADER module from NLTK\,\footnote{\,\url{https://www.nltk.org/index.html}}.
    \item Emotion and Hate-Speech features: A Transformer-based library for SocialNLP tasks\,\footnote{\,\url{https://github.com/pysentimiento/pysentimiento}}.
\end{itemize}

\begin{table}[!h]
\centering
\footnotesize
\setlength{\tabcolsep}{1.5mm}
\renewcommand{\arraystretch}{1.2}
\caption{Message (M) Features.}
\begin{tabular}{l|ll}
\hline\hline
\textbf{Sub-type} & \textbf{Feature Name} & \textbf{Description} \\ 
(\# of features) &   &  \\
\hline
\multirow{10}{*}{\textbf{Topic} (29)} & M\_TopicM1 & Likelihood that the post belongs to a specific topic in \\ 
& ... & \;\;the 19-topic scheme\,$^1$.\\ 
&M\_TopicM19 & (Same as above)\\ 
&M\_TopicMMain  & The most likely topic in the 19-topic scheme. \\ 
&M\_TopicMNum & \# of topics with likelihood\ensuremath{>}0.5 in the 19-topic scheme. \\ 
&M\_TopicG1 & Likelihood that the post belongs to a specific topic in  \\ 
& ... & \;\;the 6-topic scheme\,$^2$. \\ 
&M\_TopicG6 & (Same as above) \\ 
&M\_TopicGMain  & The most likely topic in the 6-topic scheme. \\ 
&M\_TopicGNum & \# of topics with likelihood\ensuremath{>}0.5 in the 6-topic scheme. \\ 
\hline
\multirow{10}{*}{\textbf{Language} (10)} & M\_CharNum & The number of characters of the post. \\ 
&M\_WordNum & The number of words in the post.\\ 
&M\_Grammar1 & Grammar scores on the word level. \\ 
&M\_Grammar2 & Grammar scores of the whole post. \\ 
&M\_Polarity & The orientation of the expressed tone of the post. \\ 
&M\_Subjectivity & A measure of personal opinion contained in the post. \\ 
&M\_Irony & A measure of how ironic the post is. \\ 
&M\_Offensive & A measure of how offensive the post is. \\ 
&M\_Emoji & The most likely emoji that describes the textual content. \\ 
&M\_Masculinity & Whether the language style of the text is masculine. \\ 
\hline
\multirow{5}{*}{\textbf{Readability} (11)} & M\_Readability1 & Measures of how difficult the post in English is to understand. \\ 
&... & (including: Kincaid, ARI, Coleman-Liau, FleschReadingEase, \\ 
&M\_Readability9 &  \,\,\,\,\,\,GunningFogIndex, SMOGIndex, LIX, RIX, DaleChallIndex) \\ 
&M\_Readability10 & \# of words in the post that consist of three or more syllables. \\ 
&M\_Readability11 & \# of words in the post that are not used in DaleChallIndex. \\ 
\hline
\multirow{5}{*}{\textbf{Sentiment} (5)} & M\_Sentiment1 & Negative sentiment score of the post. \\ 
&M\_Sentiment2 & Neutral sentiment score of the post. \\ 
&M\_Sentiment3 & Positive sentiment score of the post. \\ 
&M\_Sentiment4 & Compound value of M\_sentiment1--3. \\ 
&M\_SentimentMain & The most likely sentiment label based on M\_sentiment4.\\ 
\hline
\multirow{4}{*}{\textbf{Emotion} (8)} & M\_Emotion1 & The probability that the post expresses a type of emotion. \\ 
&... & (including: anger, joy, fear, disgust, surprise, sad, others.) \\ 
&M\_Emotion7 & (Same as above) \\ 
&M\_EmotionMain & The most likely emotion expressed by the post. \\ 
\hline
\multirow{4}{*}{\textbf{Hate-Speech} (4)} & M\_Hate1 & A measure of aggressiveness of the post. \\ 
&M\_Hate2 & A measure of hatefulness of the post. \\ 
&M\_Hate3 & A measure of whether the post is targeting an individual. \\ 
&M\_HsNum & \# of the above types of hate speech detected in the post. \\ 
\hline\hline
\multicolumn{3}{p{0.95\linewidth}}{\footnotesize 
$^1$\,The 19-topic scheme includes: arts\&culture, business\&entrepreneurs, celebrity\&pop\_culture, diaries\&daily\_life, family, fashion\&style, film\_tv\&video, fitness\&health, food\&dining, gaming, learning\&educational, music, news\&social\_concern, other\_hobbies, relationships, science\&technology, sports, travel\&adventure, youth\&student\_life.} \\
\multicolumn{3}{p{0.95\linewidth}}{\footnotesize 
$^2$\,The 6-topic scheme includes: arts\&culture, business\&entrepreneurs, pop\_culture, daily\_life, sports\&gaming, science\&technology. }
\end{tabular}
\label{app:Mfeatures}
\end{table}

\begin{table}[!h]
\centering
\footnotesize
\setlength{\tabcolsep}{1.5mm}
\renewcommand{\arraystretch}{1.2}
\caption{User Profile (U-P) Features}
\begin{tabular}{c|ll}
\hline\hline
\multicolumn{3}{l}{\multirow{2}{*}{\bf For Recipient (R)}} \\
\multicolumn{3}{l}{}\\
\hline 
\textbf{Sub-type} & \textbf{Feature Name} & \textbf{Description} \\ 
(\# of features) &   &  \\ 
\hline
\multirow{8}{*}{\textbf{Profile} (8)}& U-P\_R\_AccountAge & Account age in days, approximated on Bluesky by the \\ 
& & time since R's first observed post. \\ 
& U-P\_R\_FollowerNum & \# of R's followers. \\ 
& U-P\_R\_FolloweeNum & \# of R's followees (users that R is following). \\ 
& U-P\_R\_TweetNum & \# of total posts that R has posted. \\ 
& U-P\_R\_SpreadActivity & \# of R's posts / the maximal \# of posts among all users. \\ 
& U-P\_R\_FollowerNumDay & \# of followers normalised by the age of this account. \\ 
& U-P\_R\_FolloweeNumDay & \# of followees normalised by the age of R. \\ 
& U-P\_R\_TweetNumDay & \# of total posts normalised by the age of this account. \\ 
\hline
& U-P\_R\_LeaderRank & A variation of PageRank to measure the influence of R. \\ 
\textbf{Network} (3) & U-P\_R\_Indegree & \# of users who have followed and interacted with R. \\ 
& U-P\_R\_FollowS & A binary label indicating R is following S or not. \\ 
\hline
\multicolumn{3}{l}{\multirow{2}{*}{\bf For Sender (S) }} \\
\multicolumn{3}{l}{}\\
\hline 
\multicolumn{3}{c}{(Same as above except replacing `R' with `S' in feature names and descriptions.)} \\ 
\hline\hline
\end{tabular}
\label{app:Ufeatures}
\end{table}

\begin{table}[!h]
\centering
\footnotesize
\setlength{\tabcolsep}{1.4mm}
\renewcommand{\arraystretch}{1.2}
\caption{User Historical Action (U-HA) Features}
\begin{tabular}{c|ll}
\hline\hline
\multicolumn{3}{l}{\multirow{2}{*}{\bf For Recipient (R)}} \\
\multicolumn{3}{l}{}\\
\hline
\textbf{Sub-type} & \textbf{Feature Name} & \textbf{Description} \\
(\# of features) &   &  \\ 
\hline
& U-HA\_R\_TweetNum & The number of R's historical posts. \\ 
& U-HA\_R\_TweetPercent & Percentage of tweets/retweets/quotes/replies \\ 
& U-HA\_R\_RetweetPercent & \;\;in R's historical posts.\\ 
\textbf{Activity} (7) & U-HA\_R\_QuotePercent & (See above)\\ 
& U-HA\_R\_ReplyPercent & (See above)\\ 
& U-HA\_R\_InteractivePer & Percentage of reposts in R's historical posts. \\ 
& U-HA\_R\_AverageInterval & Average interval (days) between R’s historical posts. \\ 
\hline
& U-HA\_R\_RetweetedRate & Average number of retweets/quotes/replies/likes\\ 
\textbf{Popularity} (4) & U-HA\_R\_QuotedRate & \;\;received by R's historical posts. \\ 
& U-HA\_R\_RepliedRate & (See above)\\ 
& U-HA\_R\_LikedRate & (See above)\\ 
\hline
\multicolumn{3}{l}{\multirow{2}{*}{\bf For Sender (S)} } \\
\multicolumn{3}{l}{}\\
\hline
\multicolumn{3}{c}{(Same as above except replacing `R' with `S' in feature names and descriptions.)} \\ 
\hline
\multicolumn{3}{l}{\multirow{2}{*}{\bf For both R and S} } \\
\multicolumn{3}{l}{} \\
\hline
\multirow{4}{*}{\textbf{Interaction} (4)} & U-HA\_RS\_Mention & \# of times that R mentioned S in R's historical posts.\\ 
& U-HA\_RS\_MentionPer & \% of posts in which R mentioned S in R's historical posts.\\ 
& U-HA\_SR\_Mention & \# of times that S mentioned R in S's historical posts.\\ 
& U-HA\_SR\_MentionPer & \% of posts in which S mentioned R in S's historical posts.\\ 
\hline\hline
\end{tabular}
\label{app:HUfeatures}
\end{table}

\end{appendices}

\end{document}